\pdfoutput=1
\documentclass[twoside,fleqn]{article}
\usepackage{amsmath,amssymb,times,txfonts,mathrsfs,multicol,fancyhdr,float,booktabs,changepage,titlesec,cite}
\usepackage{slashed,xcolor,tikz}
\usepackage[colorlinks=true,breaklinks,linkcolor=blue,urlcolor=blue,citecolor=blue]{hyperref}
\usepackage{caption2,microtype}

\titleformat{\section}[block]{\vspace{3mm}\normalfont\fontsize{11.54pt}{\baselineskip}\selectfont\bfseries}{\thesection}{0.63em}{ }[]
\captionstyle{normal}

\newcommand{\eprint}[1]{\href{http://arxiv.org/abs/#1}{\nolinkurl{#1}}}
\makeatletter
\renewcommand{\footnoterule}{\kern6pt\hrule width 0.292\columnwidth\kern4.5pt}
\long\def\@makefntext#1{\parindent 12pt\indent\hbox{\hss{\@thefnmark)\ }}#1}
\def\@makefnmark{\hbox\textsuperscript{\@thefnmark)}}
\def\citedash{\hbox{-}\penalty\@m}
\def\@cite#1#2{[{#1\if@tempswa , #2\fi}]}
\renewenvironment{thebibliography}[1]{\section*{}\vspace{-9mm}%
  \list{\@arabic\c@enumiv~}{\settowidth\labelwidth{#1~}\leftmargin\labelwidth\advance\leftmargin\labelsep
    \usecounter{enumiv}\let\p@enumiv\@empty\renewcommand\theenumiv{\@arabic\c@enumiv}}%
  \itemsep0ex\parskip0ex\fontsize{8.03pt}{\baselineskip}\selectfont\sloppy\renewcommand{\baselinestretch}{1.08}\baselineskip10.02pt}{\endlist}
\makeatother

\usetikzlibrary{calc,arrows.meta,decorations.markings,decorations.pathmorphing}

\tikzset{
  diagram/.style={x=0.94bp,y=0.94bp,line cap=round,line join=round,font=\fontsize{9}{11}\selectfont},
  quark/.style={draw=black,line width=0.65bp,postaction={decorate},decoration={markings,
    mark=at position #1 with {\arrow{Stealth[length=3.6pt,width=2.8pt,inset=0.8pt]}}}},
  quark/.default=0.54,
  boson/.style={draw=black,line width=0.65bp,decorate,
    decoration={snake,amplitude=1.4bp,segment length=5bp}},
  gluon/.style={draw=black,line width=0.65bp,decorate,
    decoration={coil,amplitude=2.5bp,segment length=4.5bp,aspect=0.6,pre length=1bp,post length=1bp}},
  panel/.style={anchor=base,align=center,font=\fontsize{11}{13.2}\selectfont}
}

\newcommand{\cross}[1]{\draw[line width=0.7bp] (#1) +(-2.6,-2.6) -- +(2.6,2.6) (#1) +(-2.6,2.6) -- +(2.6,-2.6);}
\newcommand{\eps}{\epsilon}
\newcommand{\Li}{{\rm Li}}

\begin{document}
\begingroup\parindent=0pt
\begin{center}
  {\fontsize{16}{20}\selectfont\bfseries The Weinberg operator in the Standard Model at three loops\par}\vspace{4mm}
  {\fontsize{12}{15}\selectfont Xiang-Nan Jin, Chao-Qiang Geng, and Chia-Wei Liu\textsuperscript{*}\par}\vspace{14.7pt}
  {\fontsize{9}{11}\selectfont\itshape School of Fundamental Physics and Mathematical Sciences, Hangzhou Institute for Advanced Study, UCAS, Hangzhou 310024, China\par}\vspace{1.5mm}
  {\fontsize{9}{11}\selectfont *Corresponding author (email:~\href{mailto:chiaweiliu@ucas.ac.cn}{chiaweiliu@ucas.ac.cn})\par}
\end{center}
\vspace{1mm}
\begin{adjustwidth}{0.75cm}{0.75cm}
\fontsize{9}{11.5}\selectfont
\rule{\linewidth}{0.4pt}\par\vspace{1.5mm}
Unlike the four-quark operators of the weak interaction, which violate CP only through the relative phases of their coefficients, the three-gluon
operator of Weinberg is CP-odd by itself. We present the first complete calculation of how it descends from the weak interaction of the Standard
Model, at three loops. The amplitude is given by a one-dimensional integral and scales as
$G_F^2m_c^2m_s^2m_b^2/M_W^4$ with single logarithms of the quark masses. Matching onto three-flavor QCD at $1\,{\rm GeV}$ gives
a Wilson coefficient of $1.7\times10^{-27}\,{\rm GeV}^{-2}$, which induces a neutron electric dipole moment of about
$7\times10^{-43}\,e\,{\rm cm}$, 16 orders of magnitude below the present bound. 
The Weinberg operator thus has practically no Standard Model background at this order, and any sign of it in the next experiments would come from new physics. 
  \par\vspace{2.5mm}
\textbf{Keywords:} CP violation, electric dipole moments, effective field theories, higher-order perturbative calculations\par
\rule{\linewidth}{0.4pt}
\end{adjustwidth}
\endgroup
\vspace{6mm}

\setlength{\textheight}{24.2cm}
\renewcommand{\baselinestretch}{1.1}\baselineskip=12.02pt \parindent=10.8pt
\fontsize{10.04pt}{\baselineskip}\selectfont
\raggedcolumns
\textfloatsep=14pt % space below the figures, keeps eq. (7) on page 3
\begin{multicols}{2}
\section{Introduction}
\label{sec:introduction}

Searches for electric dipole moments (EDMs) have recently made significant progress for the $\tau$ lepton and the $\Lambda$
hyperon. The sensitivity improved threefold for the $\tau$ at Belle~\cite{Belle:2021ybo} and by three orders of
magnitude for the $\Lambda$ at BESIII, where $|d_\Lambda|<7.0\times10^{-19}\,e\,{\rm cm}$~\cite{BESIII:2025vxm}. Theoretical studies
propose observables at $e^+e^-$ colliders~\cite{He:2022jjc,He:2025ewk,Cheng:2025kpp} and relate both EDMs to new CP-odd
interactions~\cite{Huang:2025ghw,Chen:2025hyp}.

EDMs are among the most sensitive probes of new CP violation, because the phase of
the CKM matrix~\cite{Kobayashi:1973fv} contributes to them only far below the reach of
experiments~\cite{Pospelov:2005pr,Engel:2013lsa,Chupp:2017rkp,Pospelov:2025vzj,deVries:2026quu}. The neutron
EDM is bounded by $1.8\times10^{-26}\,e\,{\rm cm}$~\cite{Abel:2020pzs}. The next experiments aim at $10^{-27}\,e\,{\rm cm}$
for the neutron~\cite{n2EDM:2021yah} and at $10^{-29}\,e\,{\rm cm}$ for the
proton~\cite{pEDM:2022ytu}, while hadronic effects of the CKM phase give a neutron EDM of $10^{-32}$ to
$10^{-30}\,e\,{\rm cm}$~\cite{Khriplovich:1981ca,Gavela:1981sk,Mannel:2012qk,Seng:2014lea}. A signal
within the reach of the next experiments would come from the strong CP angle or from new physics. To find out which source is behind it, one
compares the EDMs of several systems~\cite{Choi:2026tun}, and one needs to know what the Standard Model (SM)
contributes to each CP-odd operator.

The three-gluon operator of Weinberg~\cite{Weinberg:1989dx} is the only one
of these operators at dimension
six that contains gluons alone. Unlike the four-quark operators of the weak interaction, it is CP-odd by itself. It conserves chirality, so it is not suppressed by a light-quark mass, and
new scalars generate it already at two loops~\cite{Weinberg:1989dx,Dicus:1989va}. Its evolution with
the scale is known beyond one loop~\cite{Braaten:1990gq,Boyd:1990bx,deVries:2019nsu}. Its contribution to the neutron EDM was
estimated early on~\cite{Bigi:1990kz} and later with QCD sum rules~\cite{Demir:2002gg,Haisch:2019bml}, the quark model~\cite{Yamanaka:2020kjo}
and polarized deep inelastic scattering~\cite{Hatta:2020riw}.

What the CKM phase contributes to this operator is not settled. Flavor-diagonal CP violation from the CKM phase needs four
charged-current vertices~\cite{Jarlskog:1985ht}. The EDMs of the quarks cancel at two
loops~\cite{Shabalin:1978rs} and start at three~\cite{Khriplovich:1985jr,Czarnecki:1997bu}. The Weinberg operator can also first appear at three
loops, from a closed quark loop with two $W$ bosons, and the two calculations of this loop disagree.
Reference~\cite{Booth:1992tv} finds that the operator vanishes without QCD corrections, and
ref.~\cite{Pospelov:1994uf} finds a nonzero coefficient of order $G_F^2m_b^2m_c^2m_s^2/M_W^4$ in the double-logarithmic
approximation.

EDM analyses usually start from coefficients at the weak scale and evolve them to hadronic
scales~\cite{Jenkins:2017jig,Dekens:2019ept,Naterop:2023dek}. The SM amplitude contains loops of light quarks with momenta down to their masses,
so we match it directly at a hadronic scale. There the strange quark cannot be integrated out, and its loop has to be separated from the coefficient.

In this paper we calculate the three-gluon amplitude at leading order in QCD with exact quark masses and match it onto three-flavor QCD at $1\,{\rm GeV}$. The
antisymmetry of the CKM phase in the quark flavors reduces the amplitude to a one-dimensional integral over products of one-loop
functions. After subtracting the leading strange-quark loop we find a coefficient of about
$1.7\times10^{-27}\,{\rm GeV}^{-2}$ at $1\,{\rm GeV}$. 

\section{The three-gluon amplitude}
\label{sec:amplitude}

\begin{figure*}[t]
\centering
\begin{tikzpicture}[diagram]
\newcommand{\ring}[1]{%
  \draw[quark] (45:34) arc[start angle=45,end angle=135,radius=34];
  \draw[quark] (135:34) arc[start angle=135,end angle=225,radius=34];
  \draw[quark] (225:34) arc[start angle=225,end angle=315,radius=34];
  \draw[quark] (315:34) arc[start angle=315,end angle=405,radius=34];
  \draw[boson] (135:34) .. controls (150:6) and (210:6) .. (225:34);
  \draw[boson] (45:34) .. controls (30:6) and (330:6) .. (315:34);
  \node at (112:43) {$d_j$};
  \node at (248:43) {$d_l$};
  \node at (342:44) {$u_k$};
  \node at (-21,0) {$W$};
  \node at (22,0) {$W$};
  \node[panel] at (0,-85) {#1};}
\newcommand{\outergluon}[1]{\draw[gluon] (#1:34) -- (#1:60); \cross{#1:60}}
\begin{scope}
  \ring{(a)}
  \outergluon{20} \outergluon{160} \outergluon{275}
  \node at (205:44) {$u_i$};
\end{scope}
\begin{scope}[shift={(133,0)}]
  \ring{(b)}
  \outergluon{20} \outergluon{155} \outergluon{205}
  \node at (180:44) {$u_i$};
\end{scope}
\begin{scope}[shift={(266,0)}]
  \ring{(c)}
  \outergluon{20} \outergluon{75} \outergluon{275}
  \node at (180:44) {$u_i$};
\end{scope}
\begin{scope}[shift={(399,0)}]
  \ring{(d)}
  \outergluon{20} \outergluon{55} \outergluon{80}
  \node at (180:44) {$u_i$};
\end{scope}
\end{tikzpicture}
\caption{Three-loop diagrams with the CKM phase.}
\label{fig:amplitude}
\end{figure*}
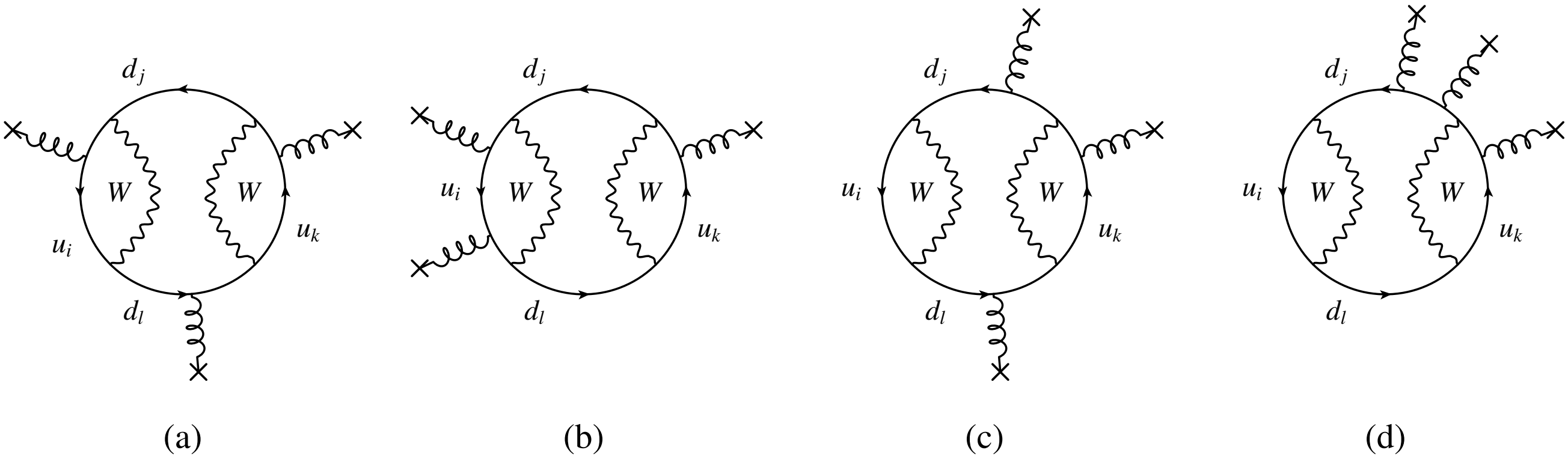

The Weinberg operator is
\begin{equation}
 O_W=\frac13f^{abc}\,G^a_{\mu\nu}\,\widetilde G^{b\,\nu\rho}\,G^{c}{}_{\rho}{}^{\mu},
 \label{eq:operator}
\end{equation}
where $\widetilde G^{\mu\nu}=\eps^{\mu\nu\rho\sigma}G_{\rho\sigma}/2$, $\eps^{0123}=+1$ and
$D_\mu=\partial_\mu-ig_sT^aG^a_\mu$. The CP-odd amplitude of three gluons starts at third order in their momenta,
where gauge invariance and Bose symmetry leave the matrix element of $O_W$ as the only structure. We write the SM
amplitude as ${\cal A}_{\rm full}=c_{\rm full}\langle O_W\rangle$, where $c_{\rm full}$ is the
coefficient for gluon momenta far below all quark masses.

The diagrams are shown in Figure~\ref{fig:amplitude}.  The quark
charge alternates along the loop, so a $W$ boson joins neighboring vertices and encloses one quark line. The
two $W$ bosons enclose either up-type quarks, as in Figure~\ref{fig:amplitude}, or down-type quarks. The CP-odd part of the CKM factor is
\begin{equation}
 {\rm Im}\bigl(V_{ij}V_{kj}^*V_{kl}V_{il}^*\bigr)=J\sum_{m,n}\eps_{ikm}\,\eps_{jln},
 \label{eq:flavor}
\end{equation}
where the up-type quarks are labeled $i$ and $k$, the down-type quarks are labeled $j$ and $l$, and
$J={\rm Im}(V_{us}V_{cb}V_{ub}^*V_{cs}^*)$. This factor antisymmetrizes the amplitude in the masses of the two up-type quarks
and in those of the two down-type quarks, so that the amplitude vanishes when two quarks of the same charge have equal
masses~\cite{Glashow:1970gm,Jarlskog:1985ht}.

We write ${\cal A}_{\rm full}={\cal A}_u+{\cal A}_d$, where the $W$ bosons enclose up-type quarks in ${\cal A}_u=c_u\langle O_W\rangle$ and
down-type quarks in ${\cal A}_d=c_d\langle O_W\rangle$, so that $c_{\rm full}=c_u+c_d$. We
calculate them in unitary gauge, as in ref.~\cite{Pospelov:1994uf}. Gluon $a$ has the incoming momentum $k_a$. We write $\varepsilon_a^\mu$ for its polarization vector times its color matrix, and
$F_a^{\mu\nu}=-i(k_a^\mu\varepsilon_a^\nu-k_a^\nu\varepsilon_a^\mu)$ for its field strength. We take the three gluons on-shell, $k_a^2=k_b^2=k_c^2=0$, with complex momenta,
since real ones would all be parallel and $\langle O_W\rangle$ would vanish.

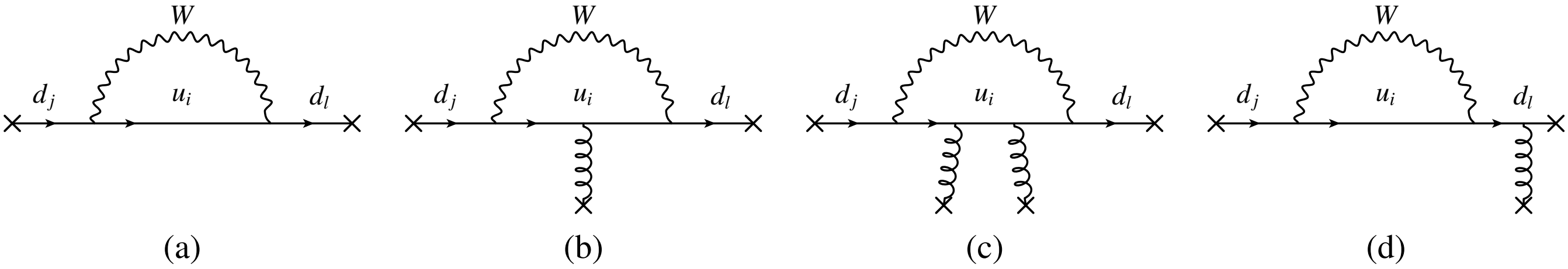
\begin{figure*}[t]
\centering
\begin{tikzpicture}[diagram]
\newcommand{\wloop}[2][0.54]{%
  \draw[quark] (-58,0) -- (-30,0);
  \draw[quark=0.24] (-30,0) -- (30,0);
  \draw[quark=#1] (30,0) -- (58,0);
  \draw[boson] (-30,0) .. controls (-26,38) and (26,38) .. (30,0);
  \cross{-58,0} \cross{58,0}
  \node at (-47,9) {$d_j$};
  \node at (0,9) {$u_i$};
  \node at (47,9) {$d_l$};
  \node at (0,37) {$W$};
  \node[panel] at (0,-46) {#2};}
\newcommand{\lowergluon}[2]{\draw[gluon] (#1,0) -- (#2,-28); \cross{#2,-28}}
\begin{scope}
  \wloop{(a)}
\end{scope}
\begin{scope}[shift={(137,0)}]
  \wloop{(b)}
  \lowergluon{0}{0}
\end{scope}
\begin{scope}[shift={(274,0)}]
  \wloop{(c)}
  \lowergluon{-10}{-14} \lowergluon{10}{14}
\end{scope}
\begin{scope}[shift={(411,0)}]
  \wloop[0.36]{(d)}
  \lowergluon{47}{47}
\end{scope}
\end{tikzpicture}
\caption{The $W$ loop $B_i(p,q)$ of Figure~\ref{fig:amplitude} with (a) no gluon, (b) one gluon, (c) two gluons and (d) a gluon on an outer quark.}
\label{fig:wloop}
\end{figure*}

We use the technique of integrating loop by loop and first integrate over the two $W$ loops at fixed momentum of the outer quarks.\footnote{This shortcut was proposed by DeepSeek-V4-Pro. The authors checked the results numerically by brute force.
This second calculation uses {\sc FeynArts}~\cite{Hahn:2000kx} and {\sc Form}~\cite{Davies:2026cci}.
It evaluates the 120 three-loop diagrams in unitary gauge numerically.
The master integrals of the mass expansion are checked with {\sc AMFlow}~\cite{Liu:2022chg}.}
We begin with the left $W$ loop of Figure~\ref{fig:amplitude}. We denote its vertex with the quark $u_i$ enclosed, without CKM factors, by $-iB_i(p,q)$,
where $p$ is the average quark momentum and $q$ the momentum absorbed from the gluons, as in Figure~\ref{fig:wloop}.
Write $p_\pm=p\pm q/2$, $S_j(p)=1/(\slashed p-m_j)$ and $P_{L,R}=(1\mp\gamma_5)/2$.
Between left-handed vertices
the antisymmetry in $j$ and $l$ gives
\begin{align}
 & P_L\bigl[S_l(p_+)\,B_i(p,q)\,S_j(p_-)-S_j(p_+)\,B_i(p,q)\,S_l(p_-)\bigr]P_R\nonumber\\* 
  &\quad =\frac{(m_j^2-m_l^2)\;2\,p\!\cdot\!q
\slashed p_+\,B_i(p,q)\,\slashed p_-  
}{(p_+^2-m_j^2)(p_+^2-m_l^2)(p_-^2-m_j^2)(p_-^2-m_l^2)} ,
 \label{eq:commutator}
\end{align}
where $2\,p\cdot q=p_+^2-p_-^2$. The factor
$2\,p\cdot q$ supplies one power of the gluon momenta.

Write $s=-p^2/M_W^2$, $y_i=m_i^2/M_W^2$ and $\sigma_{\mu\nu}=(i/2)[\gamma_\mu,\gamma_\nu]$.
The $W$ loop without gluons in Figure~\ref{fig:wloop}(a) is $B_i=\beta_i(p^2)\slashed pP_L$. By the Ward identity, the loops with gluons also contain terms proportional to
$\beta_i$. We drop all terms proportional to $\beta_i$, since they cancel in the sum of the diagrams after the antisymmetrization in $j$ and $l$. This
removes the diagrams without a gluon in a $W$ loop, such as Figure~\ref{fig:wloop}(d) and Figure~\ref{fig:amplitude}(c) and~(d). The remaining
parts of Figure~\ref{fig:wloop}(b) and~(c) are the vertices $-iB_i^{(1)}(a)$ and $-iB_i^{(2)}(a,b)$. For the on-shell projection onto $O_W$ they read
\begin{align}
 B_i^{(1)}(a) &= \frac{2\sqrt2\,G_Fg_s}{16\pi^2}\,F_a^{\mu\nu}\Bigl\{\frac{\phi(s,y_i)}{4}\bigl(\slashed p\,\sigma_{\mu\nu}+\sigma_{\mu\nu}\,\slashed p\bigr)\nonumber\\*
 &\quad {}+\frac{i\,\chi(s,y_i)}{M_W^2}\,(p\!\cdot\!k_a)\,p_\mu\gamma_\nu\Bigr\}P_L+{\cal O}(k^3),\nonumber\\
 B_i^{(2)}(a,b) &= \frac{2\sqrt2\,G_Fg_s^2}{16\pi^2}\,\frac{i\,\chi(s,y_i)}{M_W^2}\,
 \Bigl(\bigl[p\!\cdot\!\varepsilon_a,F_b^{\mu\nu}\bigr]\nonumber\\*
 &\quad {}+\bigl[p\!\cdot\!\varepsilon_b,F_a^{\mu\nu}\bigr]\Bigr)\,p_\mu\gamma_\nu P_L+{\cal O}(k^2).
 \label{eq:twogluon}
\end{align}
The one-gluon loop with enclosed quark mass $m$ gives the chromomagnetic form factor $\phi$ and
the form factor $\chi$. With $y=m^2/M_W^2$ we find
\begin{align}
 \phi(s,y) &= \int_0^1\!dz\,\frac{1-z}{\Delta}\bigl[4z^2+(2+s-y)z(1-z)\nonumber\\*
 &\quad {}+2y(1-z)\bigr],\nonumber\\
 \chi(s,y) &= \int_0^1\!dz\,\frac{z(1-z)^2}{\Delta}\Bigl[1-\frac{(2+s+y)z(1-z)}{3\Delta}\Bigr],
 \label{eq:formfactors}
\end{align}
with $\Delta=z+(1-z)(y+sz)$.

\columnbreak
The diagrams with all three gluons on the outer quarks vanish by the antisymmetry in $i$ and $k$, and those with all
three on one $W$ loop vanish by eq.~\eqref{eq:commutator} with $q=0$. To third order in the gluon momenta, the other diagrams give
\begin{align}
 {\cal A}_u &= \frac J2\sum_{\genfrac{}{}{0pt}{1}{i,k,m}{j,l,n}}\eps_{ikm}\,\eps_{jln}\int\!\frac{d^4p}{(2\pi)^4}\;{\rm Tr}\Bigl[\nonumber\\*
 &\quad {}-g_sS_l(p)\,\slashed\varepsilon_c\,S_l(p-k_c)\,B_i^{(1)}(a)\,S_j(p+k_b)\,B_k^{(1)}(b)\nonumber\\*
 &\quad {}-g_sS_l(p)\,B_i^{(1)}(a)\,S_j(p-k_a)\,\slashed\varepsilon_c\,S_j(p+k_b)\,B_k^{(1)}(b)\nonumber\\*
 &\quad {}+S_l(p)\,B_i^{(2)}(a,c)\,S_j(p+k_b)\,B_k^{(1)}(b)\nonumber\\*
 &\quad {}+S_l(p)\,B_i^{(1)}(a)\,S_j(p-k_a)\,B_k^{(2)}(b,c)\Bigr],
 \label{eq:dirac}
\end{align}
summed over the different assignments of the three gluons to $a$, $b$ and $c$, where the two gluons in $B^{(2)}$ are not ordered.  The trace includes color, and the factor $1/2$ is needed because the sum
over the quarks contains each diagram twice.

The products $\phi(s,y_i)\,\phi(s,y_k)$ and $\chi(s,y_i)\,\chi(s,y_k)$ are symmetric in $i$ and $k$ and
cancel in the antisymmetric sum, so that only the product of $\phi$ and $\chi$ is left. 
We count the powers of the gluon momenta in this product. In $B^{(1)}$ the $\phi$ term is of first order and the $\chi$ term of
second order, so the vertices of the first two diagrams already give three powers, while those of the last two give two and eq.~\eqref{eq:commutator} supplies the third. We thus set $k_a$, $k_b$ and $k_c$ to zero in
their propagators in the following.

For on-shell gluons the first two diagrams, of the
type of Figure~\ref{fig:amplitude}(a), give one half of the amplitude, and the last two, of the type of Figure~\ref{fig:amplitude}(b), the other half.
In ${\cal A}_d$ the up-type and down-type quarks are exchanged, and the complex conjugate CKM factor changes the sign of
$J$. The trace, the average over the directions of $p$ and the Euclidean integral over $p$ give
\begin{align}
 c_u &= \frac{6JG_F^2g_s^3M_W^2}{(16\pi^2)^3}\sum_{\genfrac{}{}{0pt}{1}{i,k,m}{j,l,n}}\eps_{ikm}\,\eps_{jln}\nonumber\\*
 &\quad {}\times\int_0^\infty\!ds\,s^4\,
 \frac{y_l-y_j}{2(s+y_j)^2(s+y_l)^2}\,\phi(s,y_i)\,\chi(s,y_k),\nonumber\\
 c_d &= -\frac{6JG_F^2g_s^3M_W^2}{(16\pi^2)^3}\sum_{\genfrac{}{}{0pt}{1}{i,k,m}{j,l,n}}\eps_{ikm}\,\eps_{jln}\nonumber\\*
 &\quad {}\times\int_0^\infty\!ds\,s^4\,
 \frac{y_k-y_i}{2(s+y_i)^2(s+y_k)^2}\,\phi(s,y_j)\,\chi(s,y_l).
 \label{eq:diagrams}
\end{align}
For $m_{u,d}=0$, $m_s\ll m_b$ and $m_{b,c}\ll M_W$ the
amplitude is
\begin{align}
 c_{\rm full} &= \frac{JG_F^2g_s^3}{(16\pi^2)^3}\,\frac{m_c^2m_s^2m_b^2}{M_W^4}
 \Bigl[f_1(x_t)\ln\frac{M_W^2}{m_c^2}\nonumber\\*
 &\quad {}+f_2(x_t)\ln\frac{m_b^2}{m_s^2}+f_3(x_t)+{\cal O}\bigl(m_{b,c}^2/M_W^2,\,m_s^2/m_b^2\bigr)\Bigr],
 \label{eq:leading}
\end{align}
where $x_t=m_t^2/M_W^2$.  
The first logarithm comes from $c_u$ with a charm and a top quark enclosed.  
The double logarithms cancel in the antisymmetric sum.
Reference~\cite{Pospelov:1994uf} finds the same factor $m_c^2m_s^2m_b^2/M_W^4$ for $c_u$ and $c_d$, but obtains a
double logarithm in $c_d$ and keeps only this term.

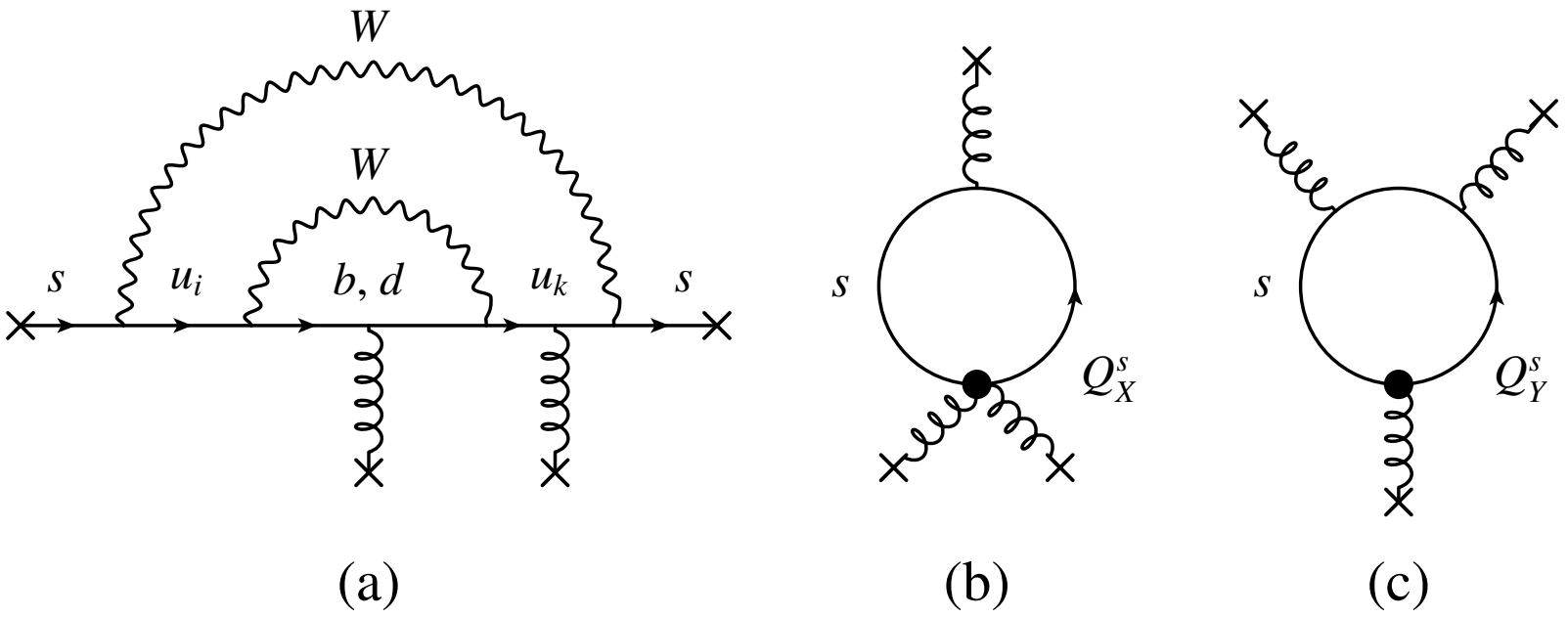
\begin{figure*}[t]
\centering
\begin{tikzpicture}[diagram]
\newcommand{\operator}[1]{\fill (#1) circle[radius=3];}
\begin{scope}
  \draw[quark] (-71,0) -- (-50,0);
  \draw[quark] (-50,0) -- (-24,0);
  \draw[quark=0.28] (-24,0) -- (24,0);
  \draw[quark=0.28] (24,0) -- (50,0);
  \draw[quark] (50,0) -- (71,0);
  \draw[boson] (-24,0) .. controls (-21,31) and (21,31) .. (24,0);
  \draw[boson] (-50,0) .. controls (-46,68) and (46,68) .. (50,0);
  \draw[gluon] (0,0) -- (0,-30); \cross{0,-30}
  \draw[gluon] (38,0) -- (38,-30); \cross{38,-30}
  \cross{-71,0} \cross{71,0}
  \node at (-64,9) {$s$};
  \node at (64,9) {$s$};
  \node at (-37,9) {$u_i$};
  \node at (37,9) {$u_k$};
  \node at (0,9) {$b$, $d$};
  \node at (0,33) {$W$};
  \node at (0,61) {$W$};
  \node[panel] at (0,-56) {(a)};
\end{scope}
\begin{scope}[shift={(124,8)}]
  \draw[quark=0.25] (270:20) arc[start angle=270,end angle=630,radius=20];
  \draw[gluon] (90:20) -- (90:46); \cross{90:46}
  \draw[gluon] (270:20) -- +(225:24); \cross{$(270:20)+(225:24)$}
  \draw[gluon] (270:20) -- +(315:24); \cross{$(270:20)+(315:24)$}
  \operator{270:20}
  \node at (-28,0) {$s$};
  \node at (27,-19) {$Q_X^s$};
  \node[panel] at (0,-64) {(b)};
\end{scope}
\begin{scope}[shift={(210,8)}]
  \draw[quark=0.25] (270:20) arc[start angle=270,end angle=630,radius=20];
  \draw[gluon] (50:20) -- (50:46); \cross{50:46}
  \draw[gluon] (130:20) -- (130:46); \cross{130:46}
  \draw[gluon] (270:20) -- (270:44); \cross{270:44}
  \operator{270:20}
  \node at (-28,0) {$s$};
  \node at (25,-19) {$Q_Y^s$};
  \node[panel] at (0,-64) {(c)};
\end{scope}
\end{tikzpicture}
\caption{Matching onto the operators of eq.~\eqref{eq:operators}. The SM diagrams (a) with an external strange quark give $C_X$ and $C_Y$. In the three-flavor theory the
strange quark forms a loop, shown in (b) for $Q_X^s$ and in (c) for $Q_Y^s$. The gluons attach to the quark lines and to the operators in all possible ways, and one example is shown for each case.}
\label{fig:matching}
\end{figure*}

The functions in eq.~\eqref{eq:leading} are
\begin{align}
 f_1(x) &= \frac{x(x^2-5x-2)}{(x-1)^3}+\frac{6x^2}{(x-1)^4}\ln x,\nonumber\\
 f_2(x) &= \frac{12(5x-3)}{x^2(x-1)^3}\,\Li_2(1-x)-\frac{2\pi^2(3x^2+4x+3)}{x^2}\nonumber\\*
 &\hspace{-1.5em} {}+\frac{2(6x^5-16x^4+51x^3-108x^2+75x-18)}{x(x-1)^6}\ln x\nonumber\\*
 &\hspace{-1.5em} {}+\frac{179x^6-667x^5+758x^4-96x^3-375x^2+369x-108}{3x(x-1)^5},\nonumber\\
 f_3(x) &= -\frac{x^2(49x^3-357x^2+363x+305)}{12(x-1)^5}\nonumber\\*
 &\quad {}-\frac{x(61x^3-122x^2+5x-4)}{2(x-1)^6}\ln x.
 \label{eq:topfunctions}
\end{align} 
Here $f_1(x)=4E_0'(x)$, where $E_0'$ is the function of the chromomagnetic penguin~\cite{Inami:1980fz,Buchalla:1995vs}.

For the numerical evaluation we take $J=3.16^{+0.13}_{-0.11}\times10^{-5}$ and
$\alpha_s(M_Z)=0.1180(9)$~\cite{ParticleDataGroup:2026}. We keep $M_W=80.3625\,{\rm GeV}$ and $m_t=172.60\,{\rm GeV}$
fixed, so that $x_t=4.61$. We evolve $\alpha_s$ and the $\overline{\rm MS}$ masses at four
loops~\cite{vanRitbergen:1997va,Vermaseren:1997fq}, matching the coupling and light masses at
$m_b(m_b)=4.186\,{\rm GeV}$ and $m_c(m_c)=1.2729\,{\rm GeV}$ through order $\alpha_s^2$~\cite{Chetyrkin:1997un}.
At $2\,{\rm GeV}$ we use $(m_u,m_d,m_s)=(2.16,4.70,92.9)\,{\rm MeV}$ with four active flavors.
The masses are also taken from ref.~\cite{ParticleDataGroup:2026}.
The two values of $c_{\rm full}$ in Table~\ref{tab:inputs} differ by almost three orders of magnitude, because the amplitude is proportional to
$g_s^3m_c^2m_s^2m_b^2$. From $M_W$ to $1\,{\rm GeV}$ each mass grows by the same factor of $2.26$, so the six powers of the masses give a factor of about $130$,
and $g_s^3$ gives a factor of about $8$. At leading order in QCD nothing compensates this running.
The leading term in eq.~\eqref{eq:leading} exceeds eq.~\eqref{eq:diagrams}
by $4\%$ at $M_W$ and $11\%$ at $1\,{\rm GeV}$.

\begin{table}[H]
\footnotesize
\caption{Running inputs at a common scale $\mu$ and the amplitude of eq.~\eqref{eq:diagrams}.}
\label{tab:inputs}
\doublerulesep 0.1pt \tabcolsep 4.2pt
\begin{tabular}{cccccc}
\toprule
 $\mu$ & $\alpha_s$ & $m_s$ (GeV) & $m_c$ (GeV) & $m_b$ (GeV) & $c_{\rm full}$ (${\rm GeV}^{-2}$)\\
\hline
 $M_W$ & $0.1203$ & $0.0543$ & $0.6391$ & $2.900$ & $2.775\times10^{-30}$\\
 $1\,{\rm GeV}$ & $0.4756$ & $0.1226$ & $1.4435$ & $6.550$ & $2.126\times10^{-27}$\\
\bottomrule
\end{tabular}
\end{table}

\section{The coefficient at the hadronic scale}
\label{sec:matching}

The amplitude $c_{\rm full}$ is the coefficient of $O_W$ for gluon momenta far below all quark masses. In a hadron the momenta are not small compared with
$m_u$, $m_d$ and $m_s$, and these quarks have to be kept as fields. We therefore match the SM onto QCD with the quarks $u$, $d$ and $s$ at a scale $\mu$ of about $1\,{\rm GeV}$.
In the light-quark contribution we set $m_u=m_d=0$ and keep the leading terms in
$m_s^2/m_b^2$ and $m_c^2/M_W^2$, with the full dependence on $m_b^2/M_W^2$.

In this theory the two $W$ bosons lead either to two insertions of $\Delta S=1$ operators of order $G_F$ or to one insertion of a flavor-conserving operator of order $G_F^2$. Two insertions of the
tree-level operator $(\bar s\gamma^\mu P_Lu)(\bar u\gamma_\mu P_Ld)$ have the real CKM factor $|V_{us}V_{ud}|^2$ and conserve CP. The CKM phase appears if one of the two is a penguin operator. The outer quarks of
Figure~\ref{fig:amplitude} are then $s$ and $d$ with small momenta, which suppresses the contribution to the three-gluon amplitude by $m_s^2/m_b^2$. At this order we need only single insertions of
\begin{align}
 {\cal H}_{\rm eff} &= c_g(\mu)\,O_W+\frac{JG_F^2g_s}{(16\pi^2)^2}\,\frac{m_c^2m_b^2}{M_W^4}\nonumber\\*
 &\quad {}\times\bigl[g_sC_X(Q_X^s-Q_X^d)+C_Y(Q_Y^s-Q_Y^d)\bigr]+\dots\,.
 \label{eq:heff}
\end{align}
The operators with two quark fields are\footnote{There is one additional operator,
$Q_{sd}=\tfrac18\bigl\{[\bar s_a(\gamma^\nu\,i\overleftrightarrow{D}{}^\lambda-\gamma^\lambda\,i\overleftrightarrow{D}{}^\nu)P_L\,s_b]\,D^\mu
+[\bar s_a(\gamma^\nu\,i\overleftrightarrow{D}{}^\mu-\gamma^\mu\,i\overleftrightarrow{D}{}^\nu)P_L\,s_b]\,D^\lambda\bigr\}
[\bar d_b(\gamma_\mu\,i\overleftrightarrow{D}_\nu-\gamma_\nu\,i\overleftrightarrow{D}_\mu)\,i\overleftrightarrow{D}_\lambda P_L\,d_a]-(s\leftrightarrow d)$,
where $a$ and $b$ are color indices. However, $\langle Q_{sd}\rangle=0\,\langle O_W\rangle$ for $m_d=0$, since the $d$-quark loop is proportional to $m_d^2$.}
\begin{align}
 Q_X^q &= i\,\bar q\,[G^\mu{}_\lambda,G_{\mu\nu}]\,\gamma^\lambda\,i\overleftrightarrow{D}{}^\nu P_L\,q,\nonumber\\
 Q_Y^q &= \bar q\,(D^\mu\widetilde G^{\lambda\nu}+D^\lambda\widetilde G^{\mu\nu})
 (\gamma_\mu\,i\overleftrightarrow{D}_\nu-\gamma_\nu\,i\overleftrightarrow{D}_\mu)\,i\overleftrightarrow{D}_\lambda P_L\,q,
 \label{eq:operators}
\end{align}
with $G_{\mu\nu}=T^aG^a_{\mu\nu}$ and $\overleftrightarrow{D}=\overrightarrow{D}-\overleftarrow{D}$ acting on the quark fields only. The dots stand for operators that do not
contribute to the three-gluon amplitude at this order for $m_{u,d}=0$, such as those with $u$ quarks.

The diagrams of Figure~\ref{fig:matching}(a) are finite, and we calculate them with the technique of Section~\ref{sec:amplitude}. For $m_b\ll M_W$ we find
\begin{align}
 C_X &= 3f_4(x_t)+\frac{f_2(x_t)}3+3f_5(x_t)\ln\frac{M_W^2}{m_b^2}+{\cal O}\bigl(m_b^2/M_W^2\bigr),\nonumber\\
 C_Y &= f_4(x_t)+f_5(x_t)\ln\frac{M_W^2}{m_b^2}+{\cal O}\bigl(m_b^2/M_W^2\bigr),
 \label{eq:cxcyleading}
\end{align}
where
\begin{align}
 f_4(x) &= -\frac{\pi^2(18x^2+20x+9)}{27x^2}\nonumber\\*
 &\hspace{-1.5em} {}-\frac{2(3x^6+6x^5+31x^4-12x^3-33x^2+34x-9)}{9x^2(x-1)^6}\,\Li_2(1-x)\nonumber\\*
 &\hspace{-1.5em} {}-\frac{11x^5-12x^4+32x^3+38x^2-59x+18}{9x(x-1)^6}\ln x\nonumber\\*
 &\hspace{-1.5em} {}+\frac{1}{162x(x-1)^5}\bigl(1074x^6-4196x^5+5413x^4\nonumber\\*
 &\quad {}-2867x^3-135x^2+819x-324\bigr),\nonumber\\
 f_5(x) &= \frac{2x^2(3x^2+6x+1)}{9(x-1)^6}\ln x-\frac{2x^2(x^2+19x+10)}{27(x-1)^5}.
 \label{eq:cyfunctions}
\end{align}

In the three-flavor theory the operators $Q_X^s$ and $Q_Y^s$ contribute to the three-gluon amplitude through the strange-quark loops in Figure~\ref{fig:matching}(b) and~(c). We calculate
them in $d=4-2\eps$ dimensions with the $\gamma_5$ of 't~Hooft and Veltman~\cite{tHooft:1972tcz,Breitenlohner:1977hr}.
We subtract their poles in the
$\overline{\rm MS}$ scheme and obtain
\begin{align}
 \langle Q_X^s\rangle &= \frac{3g_sm_s^2}{16\pi^2}\Bigl[\ln\frac{\mu^2}{m_s^2}+1\Bigr]\langle O_W\rangle,\nonumber\\
 \langle Q_Y^s\rangle &= -\frac{9g_s^2m_s^2}{16\pi^2}\Bigl[\ln\frac{\mu^2}{m_s^2}+1\Bigr]\langle O_W\rangle.
 \label{eq:elements}
\end{align}
Each loop is proportional to the squared mass of its quark, since for on-shell gluons there is no other scale. The loops of $Q_X^d$ and
$Q_Y^d$ thus vanish for $m_d=0$.

With this accuracy the matching gives 
\begin{align}
 c_g(\mu) &= \frac{JG_F^2g_s^3}{(16\pi^2)^3}\,\frac{m_c^2m_s^2m_b^2}{M_W^4}
 \Bigl[f_1(x_t)\ln\frac{M_W^2}{m_c^2}+f_3(x_t)\nonumber\\*
 &\quad {}+f_2(x_t)\Bigl(\ln\frac{m_b^2}{\mu^2}-1\Bigr)+{\cal O}\bigl(m_{b,c}^2/M_W^2,\,m_s^2/m_b^2\bigr)\Bigr].
 \label{eq:cg}
\end{align}
At $1\,{\rm GeV}$, with the full dependence on $m_b$, we obtain
\begin{equation*}
 c_g=1.67\times10^{-27}\,{\rm GeV}^{-2}.
\end{equation*}
The strange-quark loops remove $21.5\%$ of $c_{\rm full}$.

The estimate $|d_n|=(20\,{\rm MeV})\,e\,|c_g|$, which combines QCD sum rules with the quark model and has an uncertainty of about
$60\%$~\cite{Yamanaka:2020kjo}, gives with $c_g(1\,{\rm GeV})$ a neutron EDM of $7\times10^{-43}\,e\,{\rm cm}$ from $O_W$. This is about 16 orders of magnitude
below the present bound~\cite{Abel:2020pzs} and at least 10 orders of magnitude below the hadronic effects of the CKM phase.
If $O_W$ alone contributes, the bound gives $|c_g|<5\times10^{-11}\,{\rm GeV}^{-2}$.
The operators of eq.~\eqref{eq:operators} contribute to the EDM as well, through their own hadronic matrix elements.
Four-loop diagrams with a virtual gluon may avoid the factor $m_c^2m_b^2/M_W^4$ of eq.~\eqref{eq:leading} and may  give a significantly larger
contribution~\cite{Pospelov:1994uf}. They are beyond the scope of this work.

\section{Conclusions}
\label{sec:conclusions}

We have given the first complete calculation of the Weinberg operator in the Standard Model. The operator descends from the
CKM phase at three loops, and its amplitude does not vanish. The one-dimensional integral in eq.~\eqref{eq:diagrams} retains the exact quark
masses. Its leading term scales as $G_F^2m_c^2m_s^2m_b^2/M_W^4$ and contains single logarithms of $M_W^2/m_c^2$ and $m_b^2/m_s^2$.

In three-flavor QCD the strange-quark loop belongs to the matrix elements of operators with quark fields.
Subtracting its leading contribution in our scheme gives $c_g(1\,{\rm GeV})=1.7\times10^{-27}\,{\rm GeV}^{-2}$,
about $20\%$ below the full amplitude.
This coefficient induces a neutron EDM of about $7\times10^{-43}\,e\,{\rm cm}$, 16 orders of magnitude below the present bound.
The Weinberg operator thus has practically no Standard Model background at this order, and any sign of it in the next experiments would come from new physics.

\vspace{5mm}
{\linespread{1}\fontsize{8.03pt}{10pt}\selectfont
\noindent\textit{This work was supported in part by the National Natural Science Foundation of China (Grant Nos.~12547104
and 12575096), and by the China Postdoctoral Science Foundation (Grant No.~2025M773361).}
 }

\end{multicols}
\end{document}